\documentclass[journal]{IEEEtran}

\usepackage{cite}
\usepackage{amsmath,amssymb}
\usepackage{graphicx}
\usepackage{booktabs}
\usepackage{array}
\usepackage{url}

\newcommand{\brandA}{Brand~A}
\newcommand{\brandB}{Brand~B}

\newcommand{\level}[1]{\textit{#1}}

\newcommand{\authorOne}{Ishita Sharma}%
\newcommand{\authorTwo}{Hojoon Choi}
\newcommand{\authorThree}{Nah Ray Han}
\newcommand{\authorFour}{Jennifer Vardeman}
\newcommand{\shorttitle}{Automating a Content-Analysis Codebook for Bodily Exposure in Brand Imagery}

\title{Automating a Content-Analysis Codebook for Bodily Exposure in Brand Imagery: Post-Grouped Splits, Codebook-Aligned Person Gating, and Held-Out-Brand Evaluation}

\author{\authorOne, \authorTwo, \authorThree, and \authorFour%
\thanks{This research received no funding. \textit{(Corresponding author: \authorOne.)}}%
\thanks{This study analyzed publicly available, brand-generated Instagram posts. It involved no interaction or intervention with individuals and no collection of private information, and therefore did not constitute human subjects research requiring institutional review board review.}%
\thanks{\authorOne{} is with the Hewlett Packard Enterprise Data Science Institute, University of Houston, Houston, TX 77204 USA (e-mail: isharma3@central.uh.edu).}%
\thanks{\authorTwo{} and \authorFour{} are with the Jack J. Valenti School of Communication, University of Houston, Houston, TX 77204 USA (e-mail: hchoi10@uh.edu; jvardema@central.uh.edu).}%
\thanks{\authorThree{} is with the Department of Strategic Communication, Bob Schieffer College of Communication, Texas Christian University, Fort Worth, TX 76129 USA (e-mail: nah.ray.han@tcu.edu).}}

\begin{document}
\bstctlcite{IEEEexample:BSTcontrol}

\maketitle

\begin{abstract}
Communication researchers measure sexual imagery in advertising by hand-coding images against a written codebook. Automating that coding takes more than an accurate classifier: splits should respect post structure, and accuracy should be measured on held-out brands against the best constant answer. We study a four-level bodily-exposure codebook (no human, demure, suggestive, partially clad), adapted from Soley and Reid's nudity scale, on 4,005 Instagram brand images. First, we split by post: an image-level split would put a same-post image across the boundary for 33.2\% of images. Models trained on such a split score 1.7 points higher in domain on average over three training seeds, a small difference that is not statistically established. Second, a person gate applies our most-exposed-person rule by detecting people, classifying each and keeping the highest level. Third, a held-out-brand protocol reports gain over the largest-class baseline, weighted kappa and exact McNemar tests. With the gate, a ConvNeXt-Tiny classifier reaches 85.1\% four-level accuracy in domain and 77.2\% and 77.0\% on two held-out brands (corpus duplicates removed), 15.2 to 52.1 points above the constant baseline. The gate does not improve accuracy overall. It costs 1.7 to 2.0 points in domain, a significant loss with each seed. A variant that keeps person crops whole does not remove the cost. The gate has no detectable effect on one held-out brand. Its 2.7-point gain on the other is smaller with other seeds and never significant. On that brand a binary revealing-versus-not collapse scores below its constant baseline, so we recommend four-level reporting.
\end{abstract}


\section{Introduction}
\label{sec:intro}

\IEEEPARstart{H}{ow} much skin advertising shows has been measured the same way for decades: trained coders assign each image a level on a written scale. Soley and Reid's nudity scale, which distinguishes \level{demure}, \level{suggestive}, \level{partially clad} and \level{nude} dress, has anchored that literature since 1988~\cite{soley1988,reichert2012}, and the same approach is now applied to brand content on social media~\cite{choi2022}. Manual coding yields trustworthy data only when trained coders follow written instructions and their agreement is measured and found adequate~\cite{krippendorff2018,lombard2002}, and it scales poorly as corpora grow.

\begin{figure*}[t]
\centering
\includegraphics[width=0.9\textwidth]{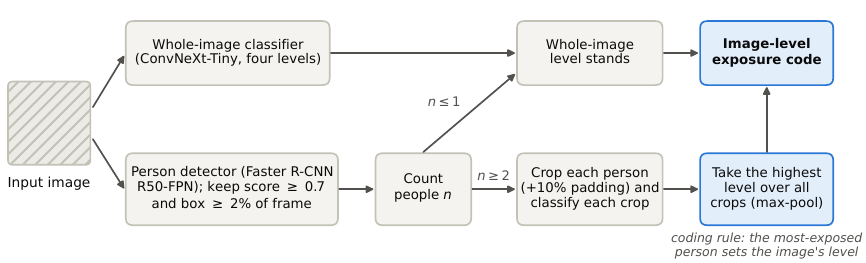}
\caption{The gated inference pipeline. A person detector counts the people in the image. With zero or one person, the whole-image prediction stands. With two or more, the same classifier labels each padded person crop and the image takes the highest level, which implements the codebook's most-exposed-person rule. The paper shows no photographs; the input is drawn as a placeholder.}
\label{fig:pipeline}
\end{figure*}

Replacing the coder with an image classifier is attractive, and computer vision is increasingly used as a measurement instrument in communication research~\cite{joo2022,williams2020,peng2018}. But a random test split hides two properties of the data. First, an Instagram post is not one image. The frames of a carousel or video post usually share models, styling and setting, and if they are split between training and test data, the test score can partly reward recognizing the post rather than coding the image. This form of leakage has inflated results in many fields~\cite{kapoor2023,roberts2017,yagis2021}. Second, a classifier trained on a few brands can learn their photographic style instead of the construct the codebook defines~\cite{geirhos2020}, so in-domain accuracy overstates what a researcher will get on a new brand~\cite{koh2021,recht2019}. Brand corpora are also skewed, so an accuracy figure means little until it is compared with the best constant answer.

We study a four-level bodily-exposure codebook on 4,005 coded Instagram brand images and make three contributions.
\begin{enumerate}
\item \emph{Post-grouped splitting.} We split by post. In our corpus 53.4\% of images share a post with at least one other corpus image, and a naive image-level split would put another image of the same post on the other side of the split boundary for 33.2\% of images. Models trained on an image-level split score 1.7 points higher in domain on average over three training seeds, a small difference that is not statistically established.
\item \emph{Codebook-aligned inference.} Under our coding rule, an image takes the level of its \emph{most-exposed} person, which a whole-image classifier can only approximate. We implement the rule literally, as a \emph{person gate}. A Faster R-CNN detector~\cite{ren2015} finds the people in an image. When it finds two or more, we classify each padded person crop and give the image the highest level (Fig.~\ref{fig:pipeline}).
\item \emph{A held-out-brand evaluation protocol.} We evaluate on two brands held out from training, after removing held-out images that duplicate corpus images. We report the gain over the largest coded class and quadratic weighted kappa with bootstrap confidence intervals~\cite{cohen1968,efron1979}, compare systems on the same images with McNemar's test~\cite{mcnemar1947,dietterich1998} in its exact binomial form~\cite{fagerland2013}, and repeat training with three seeds.
\end{enumerate}

The most informative result concerns the gate. It does not improve accuracy overall, and it can help only on group shots, where the coding rule binds. Our main results come from one training run, which we call the \emph{reported run}. In that run the gate costs 1.7 points of four-level accuracy in domain (1 prediction corrected, 11 broken, exact McNemar $p = 0.006$), and the cost recurs with each of three training seeds. A variant of the gate that keeps each person crop whole does not remove it. On one held-out brand the gate has no detectable effect ($p = 0.815$). On the other it adds 2.7 points in the reported run ($p = 0.061$) but only 1.5 and 1.0 points with the other two seeds, and the gain is not significant in any of them. On that same brand, collapsing the scale to revealing versus not revealing gives a binary accuracy \emph{below} its own constant baseline (92.4\% against 95.6\%), while four-level accuracy keeps a positive margin on every set.

\section{Related Work}
\label{sec:related}

\emph{Coding sexual imagery in advertising.} Content analyses of sexual appeals treat dress as an ordinal scale. Soley and Reid coded the models in magazine advertisements as demure, suggestive, partially clad or nude~\cite{soley1988}, and Reichert, Childers and Reid applied related measures to three decades of magazine advertising~\cite{reichert2012}. Choi et al.\ content-analyzed the Instagram posts of the most-followed fashion brands and related sexual appeals to engagement~\cite{choi2022}.

\emph{Nudity detection.} Work on nudity and pornography detection builds binary or near-binary filters for adult content~\cite{ries2014}. A content-analysis codebook instead needs graded levels whose boundaries follow the codebook's definitions.

\emph{Leakage and grouped evaluation.} Leakage is the use of information that would not legitimately be available when a model is applied, whether through its features or through training examples that are not independent of the test data~\cite{kaufman2012}, and Kapoor and Narayanan document how widely it inflates results in machine-learning-based science~\cite{kapoor2023}. Data with a hierarchical structure call for splits that keep each group on one side of the boundary~\cite{roberts2017}. In brain MRI, splitting by slice rather than by subject inflates accuracy~\cite{yagis2021}; the frames of one Instagram post are the social media counterpart of the slices of one scan. Near-duplicates across the splits of standard benchmarks raise the same issue~\cite{barz2020}.

\emph{Distribution shift.} Benchmarks such as WILDS test on domains held out from training, such as new hospitals or camera traps, where performance falls well below in-distribution performance~\cite{koh2021}. For brand imagery, the natural version of this design is to hold out whole brands.

\section{Codebook and Data}
\label{sec:data}

\emph{Codebook.} Each image receives one of four ordered levels: \level{no human}, \level{demure}, \level{suggestive} and \level{partially clad}. The levels follow Soley and Reid's nudity scale~\cite{soley1988} as applied to Instagram brand content by Choi et al.~\cite{choi2022}. In Soley and Reid~\cite{soley1988} and Reichert, Childers, and Reid~\cite{reichert2012}, images without human models were excluded from exposure coding. Choi et al.~\cite{choi2022} extended this framework for Instagram content analysis by adding \level{no human} as a separate operational category, which we retain here. When an image contains several people, it takes the level of the most-exposed person. This is our coding rule. It extends Soley and Reid's hierarchical rule, under which an advertisement took the level of its least-clothed model, with male and female models coded separately~\cite{soley1988}, to a single image-level code across all people shown. The highest level of the source scale, \level{nude}, is not a class of the model, because the training corpus contains no nude images. Held-out images coded \level{nude} are excluded from the four-level evaluation.

\emph{Corpus.} The images come from publicly available, brand-generated Instagram posts. The corpus contains 4,005 coded Instagram images from 2,652 posts. Two brands contribute 865 and 1,144 images, and a supplementary multi-brand pool contributes 1,996. Every \level{no human} and \level{partially clad} image comes from the two brands; the supplementary pool contributes only \level{demure} and \level{suggestive} images. Table~\ref{tab:data} gives the label distribution. The corpus images were independently coded by two coders, with disagreements resolved through discussion to reach consensus. The labels are the study's image-level codes and were never rewritten from detections; the detector plays no part in training. The corpus contains no video frames. The images show female models or no people.

\begin{table}[t]
\centering
\caption{Label Distribution of the Corpus Splits and the Held-Out Brands}
\label{tab:data}
\setlength{\tabcolsep}{2.5pt}
\footnotesize
\begin{tabular}{@{}lrrrrrr@{}}
\toprule
Set & No human & Demure & Sugg. & Part.\ clad & Images & Posts \\
\midrule
Train & 295 & 828 & 967 & 713 & 2,803 & 1,856 \\
Validation & 54 & 174 & 219 & 150 & 597 & 398 \\
Test (in-domain) & 65 & 187 & 200 & 153 & 605 & 398 \\
\midrule
Corpus total & 414 & 1,189 & 1,386 & 1,016 & 4,005 & 2,652 \\
\midrule
\brandA{} (cleaned)\textsuperscript{b} & 59 & 176 & 224 & 11 & 470 & 462 \\
\brandB{} & 0 & 18 & 138 & 253 & 409 & 392 \\
\bottomrule
\end{tabular}

\vspace{2pt}
\parbox{\columnwidth}{\scriptsize Corpus labels are the ones in force when the model was trained and evaluated.\textsuperscript{a} \brandA{} and \brandB{} are the two brands held out from training.\\
\textsuperscript{a}Fifteen corpus labels (10 train, 4 validation, 1 test) were revised after the model was trained. The current label counts are 414, 1,176, 1,398 and 1,017. All results except the label check in Section~\ref{sec:limitations} use the labels in force at training time.\\
\textsuperscript{b}501 coded images, less 3 coded \level{nude} and 28 that duplicate corpus images.}
\end{table}

\emph{Post structure and grouped splits.} We assign every image to its Instagram post by parsing the post shortcode from the filename and removing the suffix that numbers the frames of a carousel post. In all, 786 of the 2,652 posts (29.6\%) contribute more than one image, with up to 10 corpus images from one post, and 2,139 of the 4,005 images (53.4\%) share their post with at least one other corpus image. We call images of the same post \emph{siblings}.

We split by post. Posts, not images, are assigned to the training, validation and test sets in proportions of 70/15/15, stratified by one label per post, the alphabetically first label among its images (264 posts carry more than one label). The split between training and held-back posts uses seed 42, and the split of those into validation and test uses seed 43. The result is 2,803 training, 597 validation and 605 test images, and no post appears in more than one split. To count the images that grouping protects, we re-split the same images at random at the image level, with the same split sizes, 1,000 times. On average, 33.2\% of images then have a sibling in a different split (standard deviation 0.8\%, range 30.5\% to 35.6\%), against 0.0\% in the grouped split. Grouping by post identifier cannot detect an image that was posted again under a new identifier; Section~\ref{sec:limitations} reports a check for such copies.

\emph{Held-out brands.} Two brands held out from training were coded with the same codebook: \brandA{} (501 coded images) and \brandB{} (409). Three \brandA{} images coded \level{nude} fall outside the model's scale, and we exclude them. We removed every held-out image whose Instagram post ID or perceptual image hash matched an image in our corpus (28 \brandA{} images; none from \brandB{}), and the model is evaluated only on the rest. The evaluation sets are therefore 470 \brandA{} images and 409 \brandB{} images. Their label distributions differ sharply from the corpus and from each other (Table~\ref{tab:data}): \brandA{} is mostly \level{demure} and \level{suggestive}, with only 11 \level{partially clad} images, while 253 of the 409 \brandB{} images (61.9\%) are \level{partially clad} and none is coded \level{no human}. Unlike the corpus, both held-out sets include video frames.

\section{Method}
\label{sec:method}

\emph{Whole-image classifier.} The classifier is a ConvNeXt-Tiny network~\cite{liu2022convnext} initialized from ImageNet weights~\cite{deng2009imagenet} and implemented in PyTorch~\cite{paszke2019}. We replace its final layer with a two-layer head (512 hidden units, GELU activation, dropout 0.4) with four outputs. Training runs in three phases, and each phase starts from the final weights of the one before. The first phase trains the head alone for up to 5 epochs at learning rate $10^{-3}$. The second trains the head and the last three backbone modules (stages 3 and 4 and the downsampling layer between them) for up to 5 epochs at $10^{-4}$. The third trains the full network for up to 15 epochs at $10^{-4}$. A phase stops early when validation macro-F1 has not exceeded its best value so far for 4 epochs. We use AdamW~\cite{loshchilov2019} with weight decay $10^{-4}$, batch size 32, cross-entropy with inverse-frequency class weights and label smoothing 0.1~\cite{szegedy2016}, and class-balanced sampling with replacement. Training images are augmented with random resized crops to $224 \times 224$ pixels (scale 0.75 to 1), horizontal flips, brightness and contrast jitter of 0.15 and rotations of up to 8 degrees. Evaluation images have their shorter side resized to 256 pixels and are center-cropped to 224. We keep the checkpoint with the best validation macro-F1 across all phases. The main results of Section~\ref{sec:results} come from one training run with training seed 42, the \emph{reported run}; its best validation macro-F1 is 0.897. For the robustness checks of Section~\ref{sec:robust} we trained the same configuration again with training seeds 42, 43 and 44. The new seed-42 run gave the same whole-image prediction as the reported run on all 4,915 images that we scored (the corpus and all coded images of the two held-out brands).

\emph{Codebook-aligned person gate.} Let $f(\cdot) \in \{0,1,2,3\}$ denote the classifier's predicted level, with $0$ for \level{no human} and $3$ for \level{partially clad}. A Faster R-CNN detector with a ResNet-50 feature-pyramid backbone~\cite{ren2015,he2016resnet,lin2017fpn}, trained on COCO~\cite{lin2014coco}, returns person boxes. We keep the boxes with confidence at least 0.7 whose area is at least 2\% of the frame and call them $b_1,\dots,b_n$. The gated prediction for image $x$ is
\begin{equation}
\hat{y}(x) =
\begin{cases}
f(x) & n \le 1,\\
\max_{k=1,\dots,n} f\big(\mathrm{crop}(x, b_k)\big) & n \ge 2,
\end{cases}
\label{eq:gate}
\end{equation}
where $\mathrm{crop}(x, b_k)$ expands $b_k$ by 10\% of its width and height on each side, clipped to the frame (Fig.~\ref{fig:pipeline}). Each crop is preprocessed exactly like a whole image: it is resized and only a central square is kept. A tall, narrow person box then loses its top and bottom (Section~\ref{sec:ablation} measures this and tests an alternative). The image is the bag, the person crops are its instances and the bag label is the maximum instance label, which extends the standard multiple-instance assumption~\cite{dietterich1997mil,ilse2018} to ordinal labels. The rule is applied at inference time only, so no person-level labels are needed. The gate can change a prediction only when it detects two or more people, and it is not a monotone ``raise the level'' operator: when it fires, the whole image is not among the instances, so the highest crop level can be lower than the whole-image prediction. We set the three constants (confidence 0.7, minimum area 2\%, padding 10\%) a priori and did not tune them on any evaluation set.

\section{Evaluation Protocol}
\label{sec:protocol}

\subsection{Sets, Arms, Metrics and Tests}
\label{sec:metrics}
We evaluate on the 605-image in-domain test split and on the two held-out brands (Section~\ref{sec:data}). Every set is scored in two arms from the same checkpoint. The \emph{gated} arm is the deployed system, and the \emph{whole-image} arm disables the gate. The arms can differ only on images with two or more detected people, which we call \emph{gate-bound}.

For each set and arm we report four-level accuracy and macro-F1. We compare accuracy with the \emph{largest-class baseline} $a_0 = \max_c n_c / n$, the accuracy of always answering the most frequent coded level, which is the best any constant answer can do. We report the gain $a - a_0$ in percentage points and, where useful, the error reduction $(a - a_0)/(1 - a_0)$. Because the scale is ordinal, we report Cohen's weighted kappa~\cite{cohen1968} with quadratic weights $w_{ij} = (i-j)^2/(K-1)^2$, $K = 4$, with 95\% percentile bootstrap intervals~\cite{efron1979,efron1993} from 2,000 resamples of images. The 605 in-domain test images come from 398 posts, so we also resampled whole posts; the intervals are nearly the same (for the gated system's in-domain kappa, 0.849 to 0.921 against 0.851 to 0.917). In the held-out sets nearly every post contributes a single image (Table~\ref{tab:data}). We read kappa against the conventional bands of Landis and Koch, in which values above 0.80 are ``almost perfect'' and values from 0.61 to 0.80 ``substantial''~\cite{landis1977}. These bands are more lenient than the standards applied to human coders, for whom Krippendorff recommends $\alpha \geq 0.800$, and $\alpha \geq 0.667$ for tentative conclusions~\cite{krippendorff2018}. We also report a binary collapse, \emph{revealing} (\level{suggestive} or \level{partially clad}) versus \emph{not revealing}, with its own largest-class baseline, and the share of errors that fall on an adjacent level of the scale.

We compare the two arms on the same images with the two-sided exact (binomial) version~\cite{fagerland2013} of McNemar's test~\cite{mcnemar1947,dietterich1998}, computed on the discordant images: those that one system gets right and the other wrong. We use the exact test because the discordant images are few (12, 18 and 29 for the gate comparisons) and its type I error rate never exceeds the nominal level, although it is conservative~\cite{fagerland2013}; we call a difference significant when the exact $p$ is below 0.05. For the gate comparison on \brandB{} (Section~\ref{sec:ablation}), the verdict depends on the version of the test: the continuity-corrected chi-square recommended by Dietterich~\cite{dietterich1998} gives $p = 0.063$, close to the exact $p = 0.061$, while the mid-p version recommended by Fagerland et al.~\cite{fagerland2013} gives $p = 0.043$. We therefore do not treat this result as established, and Section~\ref{sec:seeds} shows that it also depends on the training seed. The test treats images as independent; as a check, the 95\% bootstrap interval of the in-domain accuracy difference between the two arms, from resampling whole posts, excludes zero with each seed ($-2.9$ to $-0.7$, $-3.4$ to $-0.5$ and $-3.4$ to $-0.7$ points).

\subsection{Robustness Checks}
\label{sec:robust}
After the main evaluation, and with its results known, we ran three checks. Their constructions, their tests and one selection rule, given below, were written down before any of the new models was trained. No arm, variant, checkpoint or threshold was chosen from scores on the test split or on the held-out brands. Every check uses the training recipe of Section~\ref{sec:method} unchanged and three training seeds (42, 43 and 44). A training seed does not change the data, and from here on ``seed'' means the training seed. We report each seed, and the mean and sample standard deviation over the three; predictions are never pooled across seeds. Intervals quoted for these checks are 95\% percentile bootstrap intervals from 2,000 resamples of whole posts.

\emph{Training seeds.} We scored the three post-grouped checkpoints in both arms on all three evaluation sets.

\emph{Split protocol.} We measured in two designs, both in the whole-image arm, whether and by how much models score higher when they are trained on an image-level split. In the first, we trained the same configuration on one random, label-stratified image-level split with the same split sizes. Each split protocol then has its own in-domain test set, and the two sets are not the same images. The second design is therefore paired on fixed test images. From each of the 120 test posts with more than one image we drew one image at random as a \emph{probe}; the other 207 test images of those posts are the probes' siblings. The 278 single-image test posts supply 278 \emph{control} images, which have no sibling. We compared the post-grouped training set, which holds no sibling of any test image, with one in which the 207 siblings replace 207 training images drawn at random within each source (each brand and the supplementary pool) and class, so that the counts per source and per class stay the same. Models trained on either set use the same validation split and are scored on the same 398 images. The planned test is the exact McNemar test on the probes; the controls show how much accuracy moves when no sibling is involved. We also fixed one secondary outcome in advance, as a description and not as a test: the mean probability that the model gives to the coded level.

\emph{Crop preprocessing.} We tested one alternative to the gate's crop preprocessing, fixed in advance. Each padded person crop is resized, keeping its proportions, so that its longer side is 224 pixels. It is then centered in the classifier's $224 \times 224$ input. The rest of the input is filled with the mean color used for input normalization. Nothing is cut off, so we call this the \emph{crop-preserving gate}. Where we compare the two gates, the gate of Section~\ref{sec:method} is the \emph{current gate}. The selection rule compares the whole-image arm and these gates. It selects the one with the highest four-level validation accuracy of the reported run's checkpoint. We report the crop-preserving gate on every set whatever the rule selects.

\begin{table*}[t]
\centering
\caption{Results for Both Arms on the Three Evaluation Sets}
\label{tab:main}
\setlength{\tabcolsep}{3.5pt}
\footnotesize
\begin{tabular}{@{}llrrrlrlrrr@{}}
\toprule
& & \multicolumn{6}{c}{Four-level} & \multicolumn{3}{c}{Binary} \\
\cmidrule(lr){3-8} \cmidrule(l){9-11}
Set ($n$) & Arm & Acc. & Macro-F1 & Base & Base class & Gain & $\kappa_q$ [95\% CI] & Acc. & Base & Gain \\
\midrule
In-domain (605) & \textbf{Gated} & \textbf{85.1} & \textbf{0.868} & 33.1 & suggestive & {\boldmath$+52.1$} & \textbf{0.888} [0.851, 0.917] & \textbf{91.4} & 58.3 & {\boldmath$+33.1$} \\
 & Whole-image & 86.8 & 0.882 & 33.1 & suggestive & $+53.7$ & 0.899 [0.863, 0.927] & 92.2 & 58.3 & $+33.9$ \\
\midrule
\brandA{} (470) & \textbf{Gated} & \textbf{77.2} & \textbf{0.717} & 47.7 & suggestive & {\boldmath$+29.6$} & \textbf{0.763} [0.701, 0.814] & \textbf{82.3} & 50.0 & {\boldmath$+32.3$} \\
 & Whole-image & 77.7 & 0.733 & 47.7 & suggestive & $+30.0$ & 0.777 [0.726, 0.819] & 82.3 & 50.0 & $+32.3$ \\
\midrule
\brandB{} (409) & \textbf{Gated} & \textbf{77.0} & \textbf{0.500}\textsuperscript{a} & 61.9 & part.\ clad & {\boldmath$+15.2$} & \textbf{0.672} [0.602, 0.734] & \textbf{92.4} & 95.6 & {\boldmath$-3.2$} \\
 & Whole-image & 74.3 & 0.474\textsuperscript{a} & 61.9 & part.\ clad & $+12.5$ & 0.662 [0.599, 0.720] & 91.0 & 95.6 & $-4.6$ \\
\bottomrule
\end{tabular}

\vspace{2pt}
\parbox{\textwidth}{\scriptsize The gated arm (bold) is the deployed system. Accuracies (Acc.) and baselines are in percent, gains in percentage points. ``Base'' is the largest-class baseline, the accuracy of always answering the most frequent coded level, and ``gain'' is accuracy minus base. $\kappa_q$ is quadratic weighted kappa with a 95\% bootstrap interval. The binary columns collapse the scale to revealing versus not revealing. Gains are computed from unrounded values. \brandA{} is the cleaned set. The binary baseline class is \emph{revealing} in domain and on \brandB{}. On \brandA{} the two binary classes tie (235 images each), so either constant answer scores 50.0\%.\\
\textsuperscript{a}No \brandB{} image is coded \level{no human}, but the model predicts that level twice, so the \level{no human} F1 term is zero by construction. Averaged over the three levels that occur, macro-F1 is 0.667 (gated) and 0.632 (whole-image).}
\end{table*}

\section{Results}
\label{sec:results}

\subsection{Main Results}
\label{sec:main}
Table~\ref{tab:main} gives every metric for both arms on all three sets, from the reported run. For the deployed, gated system, four-level accuracy is 85.1\% in domain, 77.2\% on \brandA{} and 77.0\% on \brandB{}. All three clear the largest-class baseline by a wide margin: 52.1, 29.6 and 15.2 points, which removes 77.8\%, 56.5\% and 39.7\% of the baseline's errors. Quadratic weighted kappa is 0.888 in domain, in the ``almost perfect'' band, and 0.763 and 0.672 on the held-out brands, both ``substantial''~\cite{landis1977}. Judged by the stricter standard used for human coders, the \brandB{} point estimate barely clears 0.667, and its interval (0.602 to 0.734) extends below it. The transfer gap is about eight points of accuracy. The gain over the baseline shrinks as the held-out label distributions become more concentrated; \brandB{}'s baseline is already 61.9\%.

\subsection{The Person Gate: Where It Changes Predictions and What It Costs}
\label{sec:ablation}
Table~\ref{tab:ablation} isolates the effect of the gate. It can bind on 18.0\% of in-domain images, 16.0\% of \brandA{} images and 34.2\% of \brandB{} images, and it changes 13, 21 and 29 predictions, respectively.

\begin{table}[t]
\centering
\caption{Person-Gate Ablation}
\label{tab:ablation}
\setlength{\tabcolsep}{4pt}
\footnotesize
\begin{tabular}{@{}lrrr@{}}
\toprule
 & In-domain & \brandA{} & \brandB{} \\
\midrule
$n$ & 605 & 470 & 409 \\
Gate-bound images & 109 (18.0\%) & 75 (16.0\%) & 140 (34.2\%) \\
Predictions changed & 13 & 21 & 29 \\
\quad corrected & 1 & 8 & 20 \\
\quad broken & 11 & 10 & 9 \\
\quad wrong $\to$ wrong & 1 & 3 & 0 \\
\quad raised / lowered & 10 / 3 & 19 / 2 & 21 / 8 \\
\midrule
Accuracy change, all images (pt) & $-1.7$ & $-0.4$ & $+2.7$ \\
\multicolumn{4}{@{}l}{\emph{Accuracy (\%), gate-bound images}} \\
\quad whole-image & 89.9 & 74.7 & 71.4 \\
\quad gated & 80.7 & 72.0 & 79.3 \\
\quad difference (pt) & $-9.2$ & $-2.7$ & $+7.9$ \\
\midrule
Exact McNemar $p$ & 0.006 & 0.815 & 0.061 \\
\bottomrule
\end{tabular}

\vspace{2pt}
\parbox{\columnwidth}{\scriptsize Gate-bound images are those with two or more detected people, the only images on which the arms can differ. A change is \emph{corrected} if the whole-image arm was wrong and the gated arm right, and \emph{broken} if the reverse. $p$ is from the two-sided exact McNemar test on corrected versus broken. Differences are computed from unrounded values.}
\end{table}

Each set gives a different answer. In domain the gate does harm, and the harm is significant: it corrects 1 prediction and breaks 11 ($p = 0.006$), lowering accuracy by 1.7 points overall and by 9.2 points on the 109 gate-bound images. On \brandA{} its effect cannot be told apart from chance, with 8 corrected against 10 broken ($p = 0.815$) and a loss of 0.4 points. On \brandB{} it corrects 20 and breaks 9, raising accuracy by 2.7 points overall and by 7.9 points on gate-bound images. At $p = 0.061$ the improvement is not established, and the reported run gives the largest gain of three training seeds (Section~\ref{sec:seeds}).

The whole-image arm suggests an interpretation of the reported run, although we have not tested it directly. On this reading, the gate can help mainly where the whole-image classifier under-reads multi-person frames, in which one person is more exposed than the scene as a whole. On \brandB{} the whole-image classifier scores 71.4\% on gate-bound images against 74.3\% overall. In domain the opposite holds (89.9\% on gate-bound images against 86.8\% overall), so there is little to repair, and every crop-level override is a chance to lose a correct answer. The reading is incomplete, however. With seed 43 the whole-image classifier again scores 71.4\% on \brandB{}'s gate-bound images, against 75.3\% overall, and the gate's gain is 1.5 points. With seed 44 it scores 77.9\% against 78.2\% overall, and the gain is 1.0 point. In the reported run, \brandA{}'s gate-bound images are also harder than average for the whole-image classifier (74.7\% against 77.7\%), but the gate does not repair them. Checking the labels of all 109 gate-bound in-domain test images under the rule does not change the in-domain result (Section~\ref{sec:limitations}), so the labels do not explain the in-domain cost.

Another candidate cause of the in-domain cost is the crop preprocessing. In the gate-bound in-domain test images, person crops are tall and narrow: 94\% are taller than wide. The preprocessing cuts off a median of 64\% of the area of these padded crops, about a quarter of the box height at the top and at the bottom. The crop-preserving gate cuts nothing off, and it does not help. In the reported run it scores 85.0\% in domain, against 85.1\% for the current gate and 86.8\% for the whole-image arm. In domain it stays below the whole-image arm in all three seeds ($-1.8$, $-2.3$ and $-2.0$ points; $p = 0.007$, $0.001$ and $0.004$). On every evaluation set and in every seed it is within one point of the current gate (Table~\ref{tab:seeds}). The selection rule selects the whole-image arm: on the validation split it scores 87.9\%, against 85.6\% for the current gate and 86.6\% for the crop-preserving gate. We still report the gated arm as the deployed system, for the reason given in Section~\ref{sec:discussion}. We tested no other crop preprocessing, so this result does not rule out that preprocessing contributes to the cost.

The gate is also not monotone. Of the changed predictions, 3 of 13 in domain, 2 of 21 on \brandA{} and 8 of 29 on \brandB{} lower the level. In absolute terms the in-domain cost is small; the loss is significant because of the ratio of 1 corrected to 11 broken.

\begin{table*}[t]
\centering
\caption{Robustness Over Three Training Seeds of the Same Configuration}
\label{tab:seeds}
\setlength{\tabcolsep}{5pt}
\footnotesize
\begin{tabular}{@{}llrrrr@{}}
\toprule
Quantity & Set & Seed 42 & Seed 43 & Seed 44 & Mean $\pm$ SD \\
\midrule
Whole-image accuracy & In-domain & 86.8 & 87.3 & 87.1 & $87.1 \pm 0.3$ \\
 & \brandA{} & 77.7 & 77.9 & 78.1 & $77.9 \pm 0.2$ \\
 & \brandB{} & 74.3 & 75.3 & 78.2 & $76.0 \pm 2.0$ \\
Gated accuracy & In-domain & 85.1 & 85.5 & 85.1 & $85.2 \pm 0.2$ \\
 & \brandA{} & 77.2 & 77.4 & 78.3 & $77.7 \pm 0.6$ \\
 & \brandB{} & 77.0 & 76.8 & 79.2 & $77.7 \pm 1.3$ \\
\midrule
Gated minus whole-image & In-domain & $-1.7$ (0.006) & $-1.8$ (0.019) & $-2.0$ (0.008) & $-1.8 \pm 0.2$ \\
 & \brandA{} & $-0.4$ (0.815) & $-0.4$ (0.815) & $+0.2$ (1.000) & $-0.2 \pm 0.4$ \\
 & \brandB{} & $+2.7$ (0.061) & $+1.5$ (0.345) & $+1.0$ (0.557) & $+1.7 \pm 0.9$ \\
Crop-preserving gate minus current gate & In-domain & $-0.2$ (1.000) & $-0.5$ (0.701) & $0.0$ (1.000) & $-0.2 \pm 0.3$ \\
 & \brandA{} & $+0.9$ (0.388) & $0.0$ (1.000) & $+0.9$ (0.289) & $+0.6 \pm 0.5$ \\
 & \brandB{} & $-0.2$ (1.000) & $+0.7$ (0.664) & $-0.7$ (0.629) & $-0.1 \pm 0.7$ \\
\midrule
Image-level split minus post-grouped split & In-domain\textsuperscript{a} & $+1.0$ & $+2.0$ & $+2.0$ & $+1.7 \pm 0.6$ \\
 & \brandA{} & $+0.9$ (0.672) & $+0.2$ (1.000) & $+1.5$ (0.382) & $+0.9 \pm 0.6$ \\
 & \brandB{} & $-1.7$ (0.443) & $-1.2$ (0.500) & $-3.7$ (0.014) & $-2.2 \pm 1.3$ \\
Siblings in training minus siblings held out & Probes & $+5.0$ (0.070) & $+2.5$ (0.549) & $+2.5$ (0.453) & $+3.3 \pm 1.4$ \\
 & Controls & $+0.7$ (0.804) & $0.0$ (1.000) & $+1.1$ (0.607) & $+0.6 \pm 0.5$ \\
\bottomrule
\end{tabular}

\vspace{2pt}
\parbox{\textwidth}{\scriptsize Seed 42 is the reported run. The sets are the in-domain test split ($n = 605$), \brandA{} (the cleaned set, $n = 470$) and \brandB{} ($n = 409$). Accuracies are in percent. Differences are in percentage points and are computed from unrounded values, so printed entries can disagree by 0.1 when added or subtracted. The two-sided exact McNemar $p$ follows in parentheses wherever the two systems of a row scored the same images. The last column is the mean and sample standard deviation over the three seeds; predictions are not pooled across seeds. The last five rows are the split-protocol check and use the whole-image arm. Probes are 120 in-domain test images, one drawn from each test post with more than one image; their same-post siblings are either held out of training or placed in it. Controls are the 278 in-domain test images that have no sibling.\\
\textsuperscript{a}Each split protocol is scored on its own in-domain test set, so no paired test applies. Each seed's 95\% interval for this difference includes zero.}
\end{table*}

\subsection{Binary Collapse and Error Structure}
\label{sec:binary}
On \brandB{}, 95.6\% of images are coded revealing. The deployed system's binary accuracy of 92.4\% therefore sits 3.2 points \emph{below} the constant answer ``revealing'', and the whole-image arm is 4.6 points below it (Table~\ref{tab:main}). A reader shown only the binary figure would see a respectable number, but compared with the constant answer it carries no evidence of transfer on this brand. Four-level accuracy keeps a positive margin over its baseline on every set and in both arms, from 12.5 to 53.7 points. In domain and on \brandA{}, where the binary classes are balanced or nearly so (baselines of 58.3\% and 50.0\%), the binary collapse is informative. We recommend reporting the four-level result, always next to its baseline.

\begin{figure*}[t]
\centering
\includegraphics[width=0.82\textwidth]{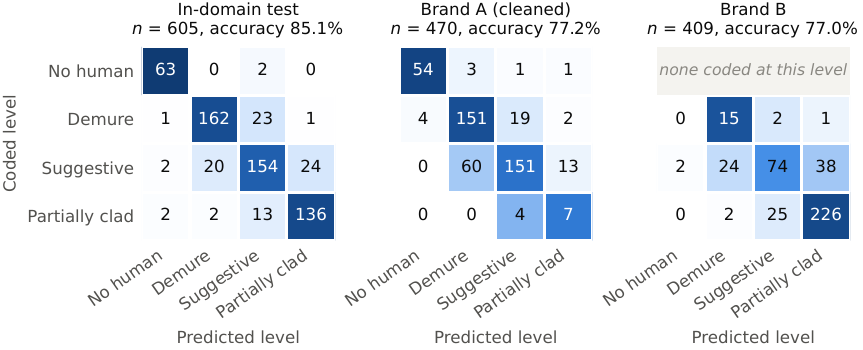}
\caption{Confusion matrices of the deployed (gated) system. Rows are coded levels and columns are predicted levels. Cells give counts, and shading gives the share of the row. No \brandB{} image is coded \level{no human}. \brandA{} and \brandB{} are the two brands held out from training.}
\label{fig:confusion}
\end{figure*}

Fig.~\ref{fig:confusion} shows the confusion matrices of the gated arm. Of the 90 in-domain errors, 81 (90.0\%) fall on an adjacent level. On \brandA{} the figure is 103 of 107 (96.3\%) and on \brandB{} 89 of 94 (94.7\%), or 273 of 291 (93.8\%) across the three sets. The typical error differs by brand. On \brandA{}, \level{suggestive} images predicted as \level{demure} account for 60 of the 107 errors (56.1\%), a systematic under-reading. On \brandB{}, confusions between \level{suggestive} and \level{partially clad} account for 63 of the 94 errors (67.0\%). The \level{no human} level is the most reliable: its recall is 96.9\% in domain and 91.5\% on \brandA{}.

\subsection{Agreement With Human Coders}
\label{sec:irr}
Two of the authors independently coded a sample of 200 coded images of the two held-out brands under the codebook and the most-exposed-person rule. Neither had access to the original labels or the model's predictions. We call them Coder~1 and Coder~2. The sample was stratified by coded level (50 images per level), so it over-represents rare levels relative to the held-out brands. Items left blank or marked unsure were excluded pairwise. Coder~1 and Coder~2 agreed exactly on 90.8\% of the 196 images both coded (ordinal Krippendorff's $\alpha = 0.967$; quadratic weighted $\kappa = 0.964$, 95\% CI [0.946, 0.979]), well above the reliability standard for human coders~\cite{krippendorff2018}, and every disagreement fell on an adjacent level. Seven sampled images duplicate corpus images, so we exclude them when comparing the model with these two coders. The deployed (gated) system agreed exactly with Coder~1 on 79.4\% of 189 images and with Coder~2 on 82.8\% of 192 (quadratic weighted $\kappa = 0.897$ and $0.910$), and on the 171 images where the two agreed it matched their label on 84.8\%. The gated system falls 8 to 11 points short of the exact agreement between Coder~1 and Coder~2.

\subsection{Stability Across Training Seeds}
\label{sec:seeds}
Table~\ref{tab:seeds} repeats the main comparisons for three training seeds; seed 42 is the reported run.

Whole-image accuracy hardly moves with the seed in domain ($87.1 \pm 0.3\%$, mean and sample standard deviation) or on \brandA{} ($77.9 \pm 0.2\%$). It moves more on \brandB{} ($76.0 \pm 2.0\%$, from 74.3\% to 78.2\%), where the reported run is the lowest of the three (in the gated arm it is the middle one). On every set and in both arms the reported run is below the three-seed mean, so the headline accuracies of Table~\ref{tab:main} do not come from a favorable run.

The gate comparison separates into one effect that is stable in size and one that is not. The in-domain cost has the same sign and nearly the same size in every seed ($-1.7$, $-1.8$ and $-2.0$ points; $p = 0.006$, $0.019$ and $0.008$). The gain on \brandB{} is positive in every seed, but it shrinks from 2.7 points in the reported run to 1.5 and 1.0 points ($p = 0.061$, $0.345$ and $0.557$) and is not significant in any of them. On \brandA{} the effect has no steady sign. We therefore do not treat the gain on \brandB{} as an established effect of the method.

\subsection{Image-Level Versus Post-Grouped Splits}
\label{sec:leak}
Here we measure whether models trained on an image-level split score higher, and by how much (Table~\ref{tab:seeds}, last five rows). In the random image-level split, 263 of the 605 test images (43.5\%) and 266 of the 597 validation images (44.6\%) have a sibling in the training set, so the checkpoints of the image-level models are also selected on leaky data. (The 33.2\% of Section~\ref{sec:data} is an average over 1,000 random image-level splits and counts the images of all three splits that have a sibling in a different split.) The image-level models score $88.7 \pm 0.8\%$ on their own test set, against $87.1 \pm 0.3\%$ for the post-grouped models. They score higher in every seed, by 1.0, 2.0 and 2.0 points (1.7 on average), but each seed's 95\% interval for the difference includes zero. Part of the gap may also reflect the test sets and not the models: the largest class is 34.5\% of the image-level test set against 33.1\% of the post-grouped one, and measured as gain over each set's own baseline the two protocols are 0.2 points apart. In a comparison that was not planned, the gap is larger on the validation split, on which each checkpoint was selected ($90.8 \pm 0.9\%$ against $87.3 \pm 0.7\%$), and there the largest class is smaller in the image-level split (34.7\% against 36.7\%). If the test-set gap came from leakage, it should sit in the test images that have a sibling in training. Within the image-level test set, those 263 images score $0.7 \pm 1.1$ points above the other 342 ($-0.6$, $+1.5$ and $+1.1$ points), and each seed's interval includes zero, so this comparison does not show that the gain is concentrated there. On the held-out brands the image-level models show no reliable gain. The difference is $+0.9 \pm 0.6$ points on \brandA{}, significant in no seed, and $-2.2 \pm 1.3$ points on \brandB{}, where in seed 44 the image-level model is significantly \emph{worse} ($p = 0.014$).

The paired design removes the difference between test sets. With the probes' siblings in training, accuracy on the 120 probes is higher in every seed, by 5.0, 2.5 and 2.5 points (from $88.1 \pm 1.0\%$ to $91.4 \pm 1.3\%$), while the 278 controls move by 0.6 points on average. The exact McNemar test on the probes is not significant in any seed ($p = 0.070$, $0.549$ and $0.453$). The 95\% interval of the probe difference excludes zero with seed 42 (0.8 to 9.8 points) and includes it with seeds 43 and 44. The secondary outcome, the mean probability that the model gives to the coded level, rises on the probes by 0.030, 0.036 and 0.027 in the three seeds, with 95\% intervals that exclude zero, and does not change detectably on the controls. The two designs are consistent in size: with 43.5\% of test images affected and about 3.3 points gained on such images, the expected gain of the image-level split is 1.4 points, against 1.7 measured (unplanned arithmetic on two estimates, not a test). The paired design also puts every sibling of a probe into training, which is the strongest form of the leak.

In this corpus, then, the measured leak is small and in the expected direction. The planned exact test establishes it in no single seed, and the image-level models show no reliable gain on new brands. We split by post regardless, because the post-grouped score is the one that estimates performance on unseen posts.

\section{Discussion}
\label{sec:discussion}

We keep the person gate because its procedure follows our coding rule, not because it improves accuracy; overall it does not, and in domain the gated arm matches labels checked under that rule less often than the whole-image arm does (Section~\ref{sec:limitations}). The gate records a level for each person it classifies, so a researcher can audit a prediction person by person. The price of that alignment can be measured, and we report it: 1.7 to 2.0 points in domain, depending on the training seed. A team that adopts the pipeline should run the same two-arm ablation on its own corpus, because the effect differs across our three sets.

For researchers who replace a coder with a classifier, we recommend six practices. (i) Split by the unit of publication, which is the post, and not by the file. The in-domain gain we measured for an image-level split was small and not statistically established, but its size cannot be known in advance, and grouping removes same-post leakage by construction. (ii) Evaluate on whole brands held out from training, after removing any held-out image that also appears anywhere in the corpus. (iii) Report every accuracy next to the best constant answer for that set. (iv) Report the full ordinal scale with a weighted agreement statistic, not a binary collapse whose baseline can exceed the model. (v) Compare pipeline variants with a paired test on the same images. (vi) Repeat training with several seeds before interpreting a difference between pipeline variants: the gate's in-domain cost recurred in every seed, while its gain on one held-out brand shrank and was significant in no seed.

\section{Limitations}
\label{sec:limitations}

\emph{Label reliability.} The corpus images were independently coded by two coders, with disagreements resolved through discussion to reach consensus. The agreement we report is between two of the authors on a sample of held-out images (Section~\ref{sec:irr}), not on the training corpus, and that sample was stratified by coded level rather than drawn in proportion to the brands.

\emph{Two held-out brands, three seeds.} The held-out evidence rests on two brands with very different label distributions. \brandA{} has 11 \level{partially clad} images, and \brandB{} has none coded \level{no human}, so per-class results for those levels are unstable or undefined. The 28 removed \brandA{} images all have copies in the supplementary pool, whose brand composition is not recorded, so other \brandA{} photographs may be in the training corpus. \brandB{} showed no overlap. Three training runs give only a coarse estimate of run-to-run variation.

\emph{One detector, fixed thresholds.} The gate uses a single COCO-trained detector with thresholds fixed a priori, and we have not measured how its effect varies with them. We tested one alternative, the crop-preserving gate, and no other. The selection rule compared the whole-image arm and the two gates on the validation split. That split had also selected each checkpoint by whole-image macro-F1, which favors the whole-image arm there.

\emph{Source confound in the corpus.} The supplementary pool contributes nearly half of the corpus (1,996 of 4,005 images) but only \level{demure} and \level{suggestive} images, so a classifier could partly learn that pool's photographic style rather than the construct. The held-out-brand evaluation checks against this but does not remove the confound.

\emph{Size of the leak.} The comparison of split protocols (Section~\ref{sec:leak}) rests on a single draw of the image-level split. Its validation split leaks like its test split, so the two protocols also differ in how their checkpoints were selected. The paired design has only 120 probes, so a non-significant result is not evidence that there is no leak. Two runs on the same training set with different seeds already differ: one is right and the other wrong on 2 to 11 of the 120 probes. Runs on the two training sets with the same seed differ in this way on 7 to 11 probes, about as many. The design also does not isolate the siblings cleanly. In a comparison that was not planned, the models with the siblings in training score 2.6 points higher on \brandA{} on average than the models with the siblings held out (3.6, 1.9 and 2.3 points; $p = 0.014$, $0.262$ and $0.161$), although the siblings share no post with either held-out brand. Exchanging 207 training images can therefore move a held-out score by about as much as the probe gain. We therefore report the size and direction of the leak and do not claim that it is established.

\emph{Re-posted images.} Splitting by post identifier keeps posts apart, not images. A fingerprint check (identical files, or two perceptual hashes that each differ by at most 5 bits) finds 18 pairs of the same image (a photograph or a text card) posted under two identifiers in the corpus, each pair with the same label in both copies. In the grouped split, 3 of the 605 test images have a copy in the training set and 1 has a copy in the validation set. We did not remove them. Without the 3 images, whole-image accuracy is 86.7\%, 87.2\% and 87.0\% in the three seeds, against 86.8\%, 87.3\% and 87.1\% with them.

\emph{Label revisions and the multi-person rule.} Fifteen corpus labels were revised after the model was trained (Table~\ref{tab:data}). Every model was trained on the earlier labels, and every result except the check below is scored against them. All fifteen are among 223 multi-person images that two coders re-checked under the most-exposed-person rule after training, resolving disagreements by consensus. Twenty-four of them are gate-bound test images. To test whether the gate's in-domain cost reflects labels that do not follow the rule, two coders also re-coded the remaining 85 gate-bound test images under the rule, again resolving disagreements by consensus, without seeing the original labels or either arm's predictions. Of these 85 labels, 82 were unchanged, and none of the gate's broken predictions was reversed. With labels checked under the rule for all 109 gate-bound test images, the gate corrects 1 prediction and breaks 12 ($p = 0.003$; gated 85.0\%, whole-image 86.8\%). Ten of the images re-checked earlier were coded again on this occasion, and the two codes agreed in 9 cases; scoring the exception with the second code gives 2 corrected and 11 broken ($p = 0.022$). The labels therefore do not explain the gate's in-domain cost.

\section{Ethics}
\label{sec:ethics}

The images are marketing content that brands posted publicly on Instagram. The study did not constitute human subjects research (see the first-page footnote). That addresses the regulatory question, but not the broader ethical one. Public availability is not consent to algorithmic scoring~\cite{zimmer2010,boyd2012}: the people in these images did not agree to have their bodies rated by a classifier. We therefore report only aggregate statistics. We release no imagery, no post identifiers and no trained checkpoint, and no image appears in this paper.

The codebook's categories are not neutral. ``Demure'' and ``suggestive'' encode a culturally specific standard of propriety, and in our corpus they were applied to images of female models. A tool that scores exposure at scale can reproduce the objectifying gaze that the underlying research sets out to measure~\cite{fredrickson1997}. The same classifier could be misused to score the sexualization of private individuals' photographs without their consent, or in surveillance and moderation systems. Platform moderation already polices content about women's bodies~\cite{gerrard2020}, and transgender and Black users report disproportionate removals of their content or accounts~\cite{haimson2021}. Large image datasets carry related harms~\cite{birhane2021}. We intend the method for aggregate research on brand communication, and we document its evaluation in the spirit of model reporting and dataset documentation~\cite{mitchell2019,gebru2021}.

\section{Conclusion}
\label{sec:conclusion}

Automating a content-analysis codebook requires an evaluation that matches how the codebook is used. We split by post, held out whole brands and compared accuracy with the best constant answer. Evaluated this way, a ConvNeXt-Tiny classifier with the gate codes four levels of bodily exposure at 85.1\% in domain and at 77.2\% and 77.0\% on two held-out brands, well above their baselines, and most of its errors fall on adjacent levels. Over three training seeds these figures are stable in domain and on one held-out brand and vary by a few points on the other. Models trained on an image-level split scored 1.7 points higher in domain on average, a small difference in the expected direction that we could not establish statistically. A person gate that implements the codebook's most-exposed-person rule does not improve accuracy overall. It lowers in-domain accuracy significantly in every seed, its gain on one held-out brand is not significant in any seed, and the one variant we tested, which keeps person crops whole, does not remove the in-domain cost. We keep the gate because its procedure follows the coding rule, and we report its cost. Because the binary collapse can fall below a constant answer on a skewed brand, we recommend reporting the four-level result next to its baseline.

\section*{Data and Code Availability}
The images, post identifiers and trained model are not released, to protect the people shown. The code is not publicly available at present; we plan to release it at a later date. The method and the evaluation protocol are described in full in this paper.

\bibliographystyle{IEEEtran}
\bibliography{refs}

\begin{IEEEbiographynophoto}{\authorOne}
is a Senior Data Scientist in the Hewlett Packard Enterprise Data Science Institute at the University of Houston. Her research focuses on building optimized deep learning and AI computation models.
\end{IEEEbiographynophoto}

\begin{IEEEbiographynophoto}{\authorTwo}
is an Associate Professor in the Jack J. Valenti School of Communication at the University of Houston. His research focuses on advertising, consumer psychology, social media, and AI-based computational methods.
\end{IEEEbiographynophoto}

\begin{IEEEbiographynophoto}{\authorThree}
is an Assistant Professor in the Department of Strategic Communication at the Bob Schieffer College of Communication, Texas Christian University. She received the Ph.D. degree in mass communication from the University of Georgia. Her research explores consumer behavior, consumer psychology, media psychology, and message effects.
\end{IEEEbiographynophoto}

\begin{IEEEbiographynophoto}{\authorFour}
is a Professor and the Director of the Jack J. Valenti School of Communication at the University of Houston. Her research focuses on strategic communication, health communication, and community-engaged translational science implementation.
\end{IEEEbiographynophoto}

\end{document}